%% file: main.tex
\documentclass[preprint,12pt]{elsarticle}

\usepackage{amssymb}
\usepackage{color, soul}
\sethlcolor{yellow}
\usepackage{amsmath}
\usepackage{amsmath}
\usepackage{rotating}
\usepackage{pdflscape}
\usepackage{geometry}
\usepackage{algorithm} 
\usepackage{float} 
\usepackage{algpseudocode} 
\usepackage{tabularx}
\usepackage{booktabs}
\usepackage{soul}
\usepackage{float}
\usepackage{booktabs}
\usepackage{multirow}
\usepackage{adjustbox}

\journal{Technological Forecasting and Social Change}

\begin{document}

\begin{frontmatter}

\title{Co-Creating Responsible AI for Public Safety: A Mixed-Method Approach Toward Understanding Stakeholder Perceptions}

 \author [Label1] {Babak Rahimi~Ardabili}
 \author [Label1] {Armin Danesh~Pazho}
 \author [Label2] {Jeri Guido}
 \author [Label3] {Philip Otienoburu}
 \author [Label4] {Jason Windett}
 \author [Label5] {Shannon Reid}
 \author [Label1] {Hamed Tabkhi}

 \affiliation[Label1]{organization={University of North Carolina at Charlotte, Department of Electrical and Computer Engineering},
 addressline={9201 University City Blvd}, 
 city={Charlotte},
 postcode={28223}, 
 state={North Carolina},
 country={USA}} 
 \affiliation[Label2]{organization={Central Piedmont Community College, Department of Criminal Justice Technology},
             addressline={11930 Verhoeff Dr}, 
             city={Huntersville},
             postcode={28078}, 
             state={North Carolina},
             country={USA}}
 \affiliation[Label3]{organization={Charlotte Center City Partners},
 addressline={200 South Tryon Street, Suite 1600}, 
 city={Charlotte},
 postcode={28202}, 
 state={North Carolina},
 country={USA}}
 \affiliation[Label4]{organization={University of North Carolina at Charlotte, Department of Criminal Justice and Criminology, School of Data Science},
             addressline={9201 University City Blvd}, 
             city={Charlotte},
             postcode={28223}, 
             state={North Carolina},
 country={USA}} 
 \affiliation[Label5]{organization={University of North Carolina at Charlotte, School of Data Science, Department of Political Science and Public Administration},
             addressline={9201 University City Blvd}, 
             city={Charlotte},
             postcode={28223}, 
             state={North Carolina},
             country={USA}} 

\begin{abstract}
Responsible deployment of AI-assisted video surveillance (A$^2$VS) for public safety requires input from community members and frontline users like security personnel, law enforcement, and small business owners. This study explores their perceptions of A$^2$VS through three in-person focus groups (n = 21) held in June 2025 and a public survey (n = 410) conducted in Charlotte, NC from August to September 2023.
Findings show broad support: over 63\% of focus group participants expressed positive views, and 85\% of survey respondents saw the technology as at least somewhat beneficial. Key concerns included real-time anomaly detection, scalability, and system learning. Random forest analysis of the survey showed education and ethnicity as the top predictors, with white, more educated individuals showing greater support.
To synthesize insights, we introduced the Alignment–Tension–Gap (ATG) quadrant map by quantifying cross-group attention and within-group agreement. Alignment topics like notification features were discussed in ~100\% of groups with ~100\% agreement. Tension topics like real-time detection appeared in 55\% of groups but had only 10\% agreement. Emerging gaps like business insights were raised in 25\% of groups and showed ~70\% agreement, pointing to opportunities for innovation.

\end{abstract}



\end{frontmatter}



\section{Introduction}
\label{Intro}
The increasing integration of artificial intelligence (AI) into surveillance systems has driven significant debate on public safety, security, and social trust. Traditional closed-circuit television (CCTV) systems have long played a critical role in monitoring public spaces; however, these systems predominantly operate in a passive manner, using them as a post-event reference tool, rather than as a real-time proactive tool. These passive systems are also labor intensive, cognitively dependent, and biased toward user perception \cite{raty2010survey, yang2024impact, xiang2022being}. As urban environments become increasingly complex, stakeholders in the safety ecosystem such as security personnel, law enforcement officials, business owners, public place managers, city officials, urban planners, and policymakers are seeking more efficient, proactive and context-sensitive surveillance solutions \cite{AlHashemi2024DevelopmentOS, wereda2021importance, schuck2017prevalence, joyner2024use}. This need has driven the emergence of AI-Assisted Video Solutions (A$^2$VS) as a transformative tool in public safety infrastructure.

A$^2$VS offers several key advantages that enhance traditional surveillance frameworks \cite{ardabili2022understanding}. First, AI-driven surveillance significantly improves efficiency by automating the detection of anomalous behaviors and potential threats, reducing the cognitive load on monitoring personnel. This automation facilitates faster response times and improved resource allocation \cite{sharma2024smart}. Second, A$^2$ VS improves robustness and consistency by minimizing human error and ensuring continuous monitoring. AI algorithms are designed to maintain consistent performance, even in dynamic and unpredictable environments \cite{alghafri2025balancing}. Moreover, A$^2$VS extends beyond traditional public safety applications by allowing insights into crowd management, retail analytics, and environmental monitoring. This expanded utility transforms surveillance systems from purely reactive tools into proactive solutions capable of supporting larger societal needs \cite{kumariadvancements, hampapur2008smart}.

Contextually, A$^2$VS systems generally have two levels of use cases: (1) individual-level applications, which are used by private users to improve safety on personal properties, and (2) public-level applications, where A$^2$VS is deployed in urban and community spaces to monitor behaviors and prevent threats \cite{motlagh2017uav}. These two levels present distinct challenges. Individual-level use cases typically involve more controlled environments and clearly defined objectives, whereas public-level deployments must address more complex and dynamic conditions, including diverse stakeholder needs, broader ethical considerations, and higher variability in potential threats. Successful implementation at each level therefore requires addressing different technical, operational, and societal challenges \cite{lett2010cctv}. From a top point of view, there are two types of stakeholders in public A$^2$VS settings: (1) citizens who use public spaces and are subject to these technologies, and (2) institutional actors and immediate users who deploy, manage, or interact with these systems operationally.\cite{schuck2017prevalence}. 

There are studies that explored the public perception of A$^2$VS from different points of view. Some studies focused on social components\cite{kashef2021smart, schoenherr2020understanding, lysova2025intersecting, ardabili2024exploring}, some researchers addressed the willingness to use such a system in various settings and environments \citep{mujirishvili2023acceptance, percy2024user}, and some researchers explored the technical and environmental challenges to successful deployment \cite{shehata2008video, ezzat2021horizontal, yao2023integrating}. In addition to these efforts, scholars such as Weiner (2024) \cite{weiner2024experiencing} and Parvez (2024) \cite{parvez2024application} used different qualitative and quantitative studies to explore immediate users in different settings. Successful implementation of A$^2$VS requires a deep understanding of immediate user needs and requirements to set up the system that works best for them. Especially given the context-specific nature of anomaly detection \cite{alinezhad2023understanding}, when A$^2$VS is intended to be used for downstream tasks such as anomaly detection, understanding the users' definition of anomalous behavior and how they perceive the effectiveness of such system becomes more critical. 

In this study, we focus on understanding the perceptions of law enforcement officials, security personnel, and local business owners about the use of A$^2$VS for public safety.These groups were selected because they are among the primary stakeholders who interact directly with or are significantly affected by such technologies in everyday public spaces \cite{apostolakis2022darlene, troisi2022managing, hagen2018you}.  While these groups provide critical operational and implementation perspectives, they primarily represent immediate users and institutional stakeholders rather than the broader public. Accordingly, the focus groups were designed to capture implementor-facing insights on system usability, operational constraints, and governance considerations, rather than to fully represent community-level perceptions. Law enforcement and security personnel are typically responsible for using and interpreting the output of these systems, while local business owners often operate in areas where surveillance technologies are deployed and may be subject to or benefit from their use \cite{sivalakshmi2024smart, rashvand2025shopformer, ardabili2023understanding}. By focusing on these stakeholders, the study aims to capture practical, experience-based insights that can inform more grounded and effective public policy decisions.

In this paper, we employ a focus group methodology as the most suitable approach to collect and bring multi-perspective in-depth insights \cite{rabiee2004focus} along with quantitative analysis as a triangulation method to improve the reliability and external validity of the study. This focus complements the survey component of our study, which captures broader public perspectives (n = 410), allowing us to triangulate implementor insights with community-level attitudes in a mixed-method framework. Focus groups provide an interactive environment where participants can express their concerns, reflect on each other's points of view, and collectively identify potential solutions \cite{o2018use}. This method is particularly valuable for exploring complex sociotechnical issues \cite{akyildiz2021overview} such as AI surveillance, where diverse perspectives and competing priorities must be reconciled. We aim to uncover the key pain points, practical considerations and expectations that stakeholders have when it comes to deploying A$^2$VS in public safety contexts. We are particularly interested in understanding the everyday challenges, concerns about privacy and accuracy, and the operational needs of those who directly engage with these technologies. Our approach is grounded in a user-centric perspective, emphasizing the importance of stakeholder experiences and values to guide the responsible design, implementation, and governance of AI-assisted surveillance systems.

To realize this, we conducted three structured focus group sessions in June 2025 in the City of Charlotte, North Carolina with a total of 21 participants. These sessions included individuals from three immediate user groups: law enforcement officials, local business owners, and security personnel. The participants represented a variety of demographic backgrounds: 43\% female, 43\% male, and 14\% identified as other; 43\% identified as African American / Black, 38\% as white / Caucasian, and the remaining were Asian or mixed. Educationally, almost 48\% had a bachelor's degree, 29\% had some college or associate degree, and 14\% had a master's degree or higher. Each 90-minute session followed a consistent format with three segments: general safety perceptions, reactions to a demonstration of the A$^2$VS system, and review of the application interface.

To complement the qualitative data and broaden our understanding of public perception, we analyzed the responses of a city-wide public survey (n = 410) conducted in Charlotte, NC during September and August 2023 \cite{ardabili2024exploring}. Using machine learning techniques including random forest classification and cluster analysis, we identified four public perception profiles. Optimistic supporters, cautious acceptors, concerned supporters, and privacy advocates. To bridge the two data sets and provide a structured interpretation of the findings of the group, we developed the quadrant map of alignment - tension - gap (ATG), a mixed-methods tool that visualizes how widely and consistently a theme is perceived between groups of stakeholders. The ATG framework allowed us to clearly organize where different groups aligned, disagreed, or showed early interest around key themes, such as notification characteristics (discussed in 100\% of groups with ~100\% agreement), real-time anomaly detection (55\% coverage with only 10\% agreement) and business insights (asserted in 25\% of groups with ~70\% agreement). These insights form the backbone of the policy implication and support our broader aim of co-creating responsible and context-aware A$^2$VS systems.

This research informs policymakers, technology developers, and public safety agencies on the real-world implications of the deployment of AI-assisted video systems. By grounding policy recommendations in stakeholder input, it supports the development of responsive public safety technologies that are co-created with end users. The target audience includes municipal leaders, law enforcement administrators, regulators, and advocacy groups that shape AI governance in public spaces. The results of public surveys and stakeholder focus groups show a broad agreement on the value of A$^2$VS systems, along with the call for customization to suit specific needs. Common concerns include data ownership, system transparency, and privacy. The study also highlights policy and design gaps, particularly around system limitations, and identifies key tension points, such as real-time anomaly detection, scalability, and operational use cases that require further policy attention. Our main contributions to the literature on responsible AI and public safety can be summarized as follows:

\begin{itemize}
\item We provide insights into how A$^2$VS immediate users perceive the benefits, risks, and challenges of deploying these systems in public safety contexts.
\item We identify areas of alignment, potential tensions, and perceptual gaps by introducing a novel Alignment, Tension, Gap (ATG) quadrant map in how A$^2$VS is viewed by different stakeholders, including immediate users and the general public.
\item We offer actionable recommendations for policymakers, system designers, and city officials by presenting our findings in user-driven perspectives, thus supporting more inclusive, needs-based policy development and technology design in the public safety domain.
\end{itemize}

The remainder of this paper is structured as follows. Section \ref{Review} provides a comprehensive review of existing research on exploring the perception of AI by stakeholders in public safety. Section \ref{Method} outlines the methodology, detailing the focus group approach and data analysis techniques. Section \ref{result} presents the results, including a focus group study and a more advanced analysis of a survey-based citizen study. Finally, Section \ref{discuss} discusses the findings, interprets their implications, and presents policy implications for ensuring responsible deployment of AI technologies.

\section{Related Works}\label{Review}

\subsection{AI and Video Surveillance for Public Safety}
Traditional CCTV systems have been used for decades to improve public safety in urban spaces. Studies show that, while their impact varies, these systems can reduce crime, particularly in areas like parking lots and transit stations \citep{Piza2019}.

More recently, AI-assisted video surveillance (A$^2$VS) has added new capabilities, including real-time threat detection, facial recognition, and behavior analysis. These tools are being adopted by cities globally, often as part of “smart city” initiatives \citep{Feldstein2019}. In the U.S., agencies are increasingly using AI for license plate reading, crowd analysis, and automated alerts. According to a recent national survey, most law enforcement officers support AI integration and believe it enhances public safety \citep{Mark43_2025}.

While promising, the full impact of A$^2$VS on crime prevention and public trust still needs thorough evaluation. As with earlier video surveillance systems, outcomes will depend on how these technologies are implemented and monitored.

\subsection{Stakeholder Perspectives on Surveillance Technology}
Stakeholder views on A$^2$VS vary by role. Law enforcement tends to support surveillance tools, citing improvements in response time and evidence gathering. Officers often see AI as an efficiency tool that helps reduce crime while managing limited resources \citep{Gill2005}. However, there are concerns about over-reliance on automation and the need for proper oversight.

Security personnel—such as camera operators or guards—generally value surveillance but are cautious about false positives or system errors. They rely on their experience to validate alerts and often see AI as a support tool, not a replacement \citep{Jacobs2024}.

Business owners typically support surveillance when it makes their neighborhoods feel safer and brings faster police response. Programs like Detroit’s Project Green Light show that when businesses are involved in public-private surveillance partnerships, they often report higher satisfaction with safety outcomes (Circo et al., 2020)\citep{Circo2020}. That said, concerns remain around privacy, cost, and how surveillance may affect customer perceptions.

\subsection{Social and Ethical Implications of AI Surveillance}
Alongside potential benefits, A$^2$VS raises important ethical and social questions. Privacy is a major concern, especially when AI is used for real-time monitoring and facial recognition \citep{Taylor2016}. Public attitudes reflect this tension: people often support safety goals but worry about being watched too closely or without consent (Pew Research Center, 2019)\citep{PEW2019}.

Bias in AI is another critical issue. Studies have shown that facial recognition tools are less accurate for people of color, especially Black women \citep{Buolamwini2018}. This raises concerns about wrongful surveillance or unequal treatment, especially in over-policed communities.

Trust and legitimacy matter as well. People are more likely to support surveillance when it's implemented transparently and with community input. Without these safeguards, AI surveillance can be seen as intrusive or unfair, undermining the very safety it’s meant to promote.

\subsection{Methodological Approaches to Studying Perceptions of Surveillance}
Focus groups are a valuable method for exploring how stakeholders perceive surveillance. They allow participants to share nuanced views and explain their reasoning in ways that surveys may miss (Morgan, 1997)\citep{Morgan1997}.

Recent studies have used focus groups to explore perceptions of automated enforcement tools and AI surveillance, especially in communities with concerns about over-policing (Rennert, 2023)\citep{Rennert2023}. These discussions often surface both hopes—such as reduced crime—and concerns like bias or lack of control over how technology is used.

This method is especially useful for understanding groups like law enforcement, business owners, or local residents, who may each see the same system very differently. When combined with interviews or surveys, focus groups provide a fuller picture of stakeholder perspectives, which is essential for making A$^2$VS systems more responsive and equitable (Ardabili et al., 2024)\citep{ardabili2024exploring}.

\section{Methodology}
\label{Method}
In this section, our methodology including conducting focus group study and the data analysis approaches are being discussed. The research design, the recruitment process, structure of the sessions, data collection and analysis methods, and reliability and validity of the study is discussed in this section.   
\subsection{Research Design}
\begin{figure}[h!]
    \centering
    \includegraphics[width=1\linewidth, trim=291 -120 30 60, clip]{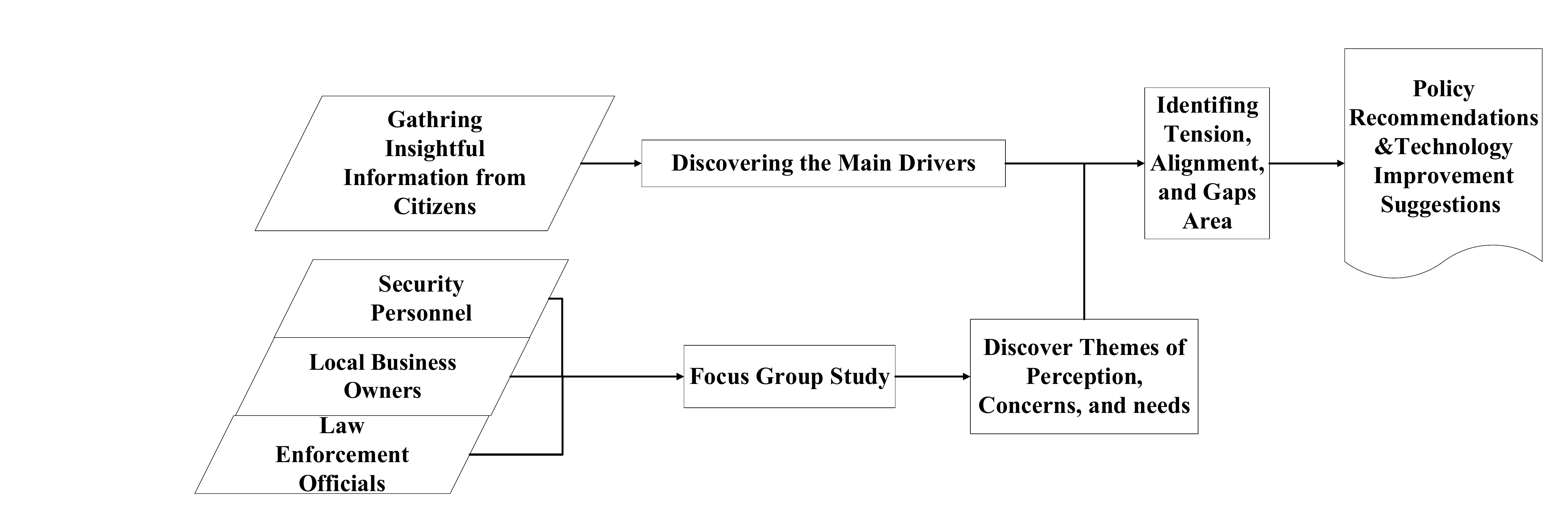}
    \vspace{-2cm}
    \caption{Research workflow illustrating the integration of survey and focus group analyses to identify key themes and derive alignment, tension, and gaps (ATG) for policy recommendations. The figure reflects the analytical framework rather than the chronological sequence of the study.}\label{Flowchart}
\end{figure}

 Our research design follows a structured and systematic approach aimed at gathering diverse stakeholder insights, gathering insightful information from citizens, and developing actionable recommendations for AI-enabled public safety solutions. The overall research design is visually represented in Figure~\ref{Flowchart}. The research process was structured across three major stages: (1) Exploring Citizen's perceptions, (2) Focus Group Study, and (3) Recommendation Development.
 
The first stage, involved gathering and synthesizing the information from citizens. In this stage we used the survey instrument and data collected throughout an extensive survey study conducted in 2023 in Charlotte, NC \cite{ardabili2024exploring}. We used methodological approach to capture profiles of user clusters to understand their needs, perceptions, and understanding of surveillance systems.  In the second stage we conducted a series of focus group discussions with key stakeholders, including security personnel, local business owners, and law enforcement officials. This stage aimed to explore participants' perceptions, concerns, and needs regarding public safety technologies. Moderators guided these discussions following a structured format to ensure the collection of consistent and comprehensive data. Finally, the third stage synthesized the insights gained from the focus groups and the insightful information gathered to formulate practical recommendations. These recommendations encompassed both policy adjustments and technological improvements aimed at enhancing the responsible deployment of AI in public safety contexts.

\subsection{Recruitment and Selection Criteria}

It is important to note that the focus group design intentionally targeted institutional and immediate user groups (law enforcement, security personnel, and local business owners). These participants were selected to capture implementation-oriented perspectives, including operational challenges, system requirements, and governance considerations associated with A$^2$VS deployment. Broader community perspectives were incorporated separately through the survey component of this study. The recruitment process was designed to ensure the participation of individuals with relevant knowledge and experience in public safety contexts. To achieve this, a combination of targeted invitations and snowball sampling was employed. Initial participants were identified through established connections with public safety organizations, business associations, and law enforcement agencies. These groups were contacted directly to identify individuals with practical experience in security management, local business operations, or public safety enforcement.

Once initial participants were confirmed, snowball sampling was used to expand the participant pool by encouraging confirmed participants to recommend others with similar professional backgrounds. This method helped reach individuals who may not have been part of formal networks but possessed valuable insights relevant to the study.

The primary criteria for participant selection were: \begin{itemize} \item \textbf{Professional Experience:} Participants required a minimum of one year of experience in roles related to public safety, law enforcement, or business management. \item \textbf{Familiarity with Technology:} While AI expertise was not required, participants were expected to have some awareness of video surveillance systems, security tools, or related technologies. \item \textbf{Availability:} Participants were required to attend the entire focus group session and contribute actively to the discussion. \end{itemize}

All participants were provided with detailed information about the study's objectives, confidentiality measures, and their rights before providing informed consent. 

\input{Tables/Demographics}

Table~\ref{desc} summarizes the demographic characteristics of the participants involved in the study. The sample included individuals from diverse age groups, with participants aged 18-34 and 35-49 each representing 38.1\% of the sample, while 23.8\% were aged 50-64. The gender distribution was balanced, with 42.9\% identifying as female and 42.9\% as male, along with 14.2\% identifying otherwise. Racial demographics reflected a mix of White/Caucasian (38.1\%), African American/Black (42.9\%), Asian (9.5\%), and Mixed/Other (9.5\%). In terms of education, most participants held a bachelor's degree (47.6\%), while others had a master's degree or higher (14.3\%), some college education (28.6\%), or a high school diploma or less (9.5\%).

\subsection{Structure and Procedure}
The focus group sessions followed a structured format designed to explore participants' perceptions, concerns, and expectations regarding public safety and A$^2$VS. Each session lasted approximately 90 minutes and consisted of three distinct phases, ensuring a clear progression from general discussions to technology demonstrations and participant feedback.

\paragraph{Phase 1: Perception of Safety and Current Surveillance Technologies}
The first phase began with a series of open-ended questions designed to understand participants' perceptions of public safety in their local environments. Participants were asked to describe their concerns, perceived threats, and current methods employed to ensure safety. This included discussions about existing surveillance systems, security practices, and the role of technology in public safety. This phase provided valuable insights into participants' baseline understanding and expectations regarding surveillance technologies.

\begin{figure}[h!]
    \centering
    \includegraphics[width=1\linewidth, trim=60 0 60 60, clip]{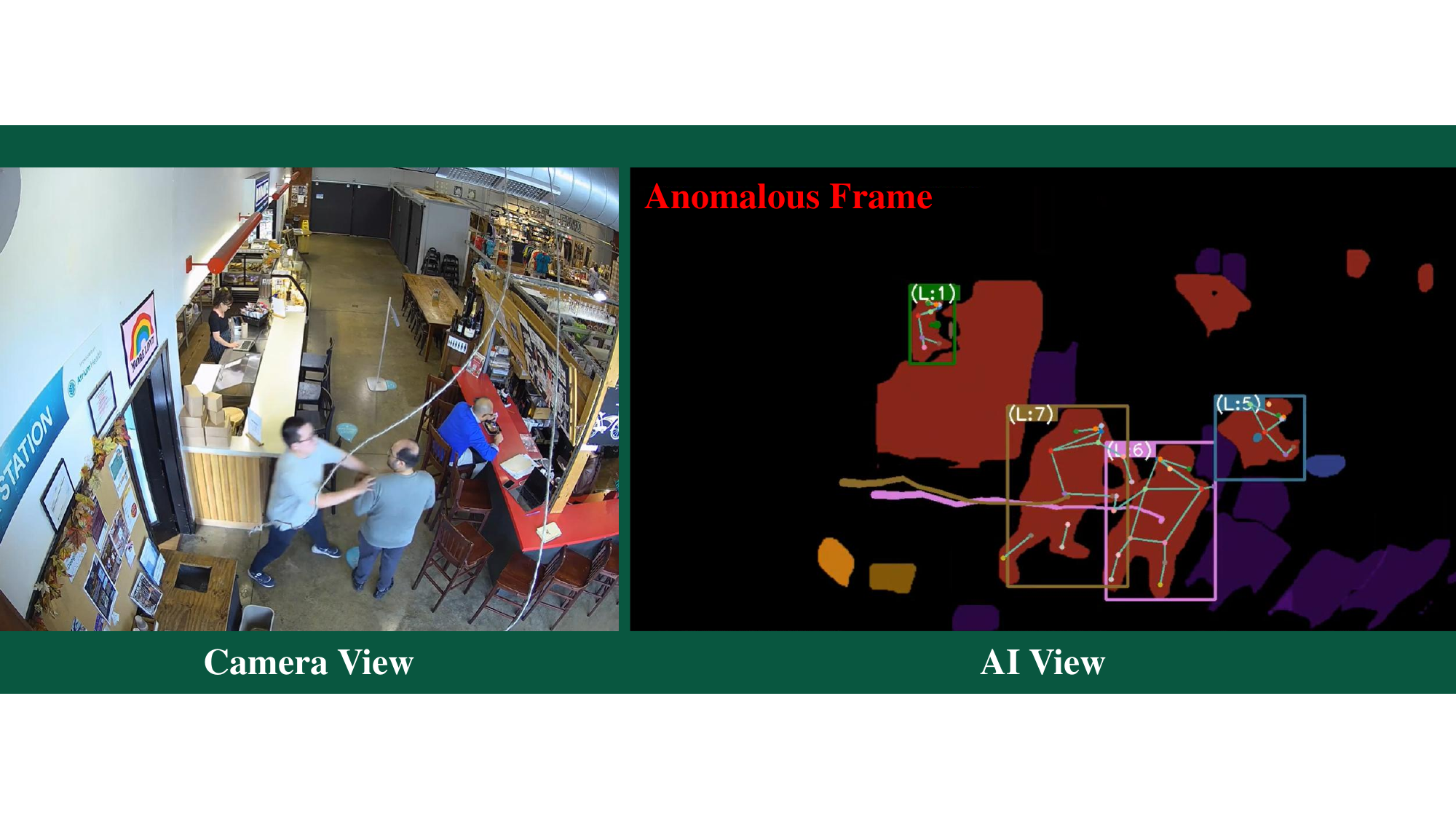}
    \vspace{-2.5cm}
    \caption{Screenshot from the system demonstration video presented to the respondents, illustrating an anomaly detection scenario in action.}\label{SysDemo}
\end{figure}

\paragraph{Phase 2: Demonstration of the A$^2$VS Technology}
In the second phase, participants were presented with a demonstration of the A$^2$VS technology. This demonstration, illustrated in Figure~\ref{SysDemo}, showcased the system's key features, such as real-time monitoring, alert generation, and data visualization capabilities. Following the demonstration, participants were encouraged to share their initial impressions, concerns, and general opinions about the system's functionality, security implications, and potential impact on public safety.

\begin{figure}[h!]
    \centering
    \includegraphics[width=1\linewidth, trim=60 52 60 60, clip]{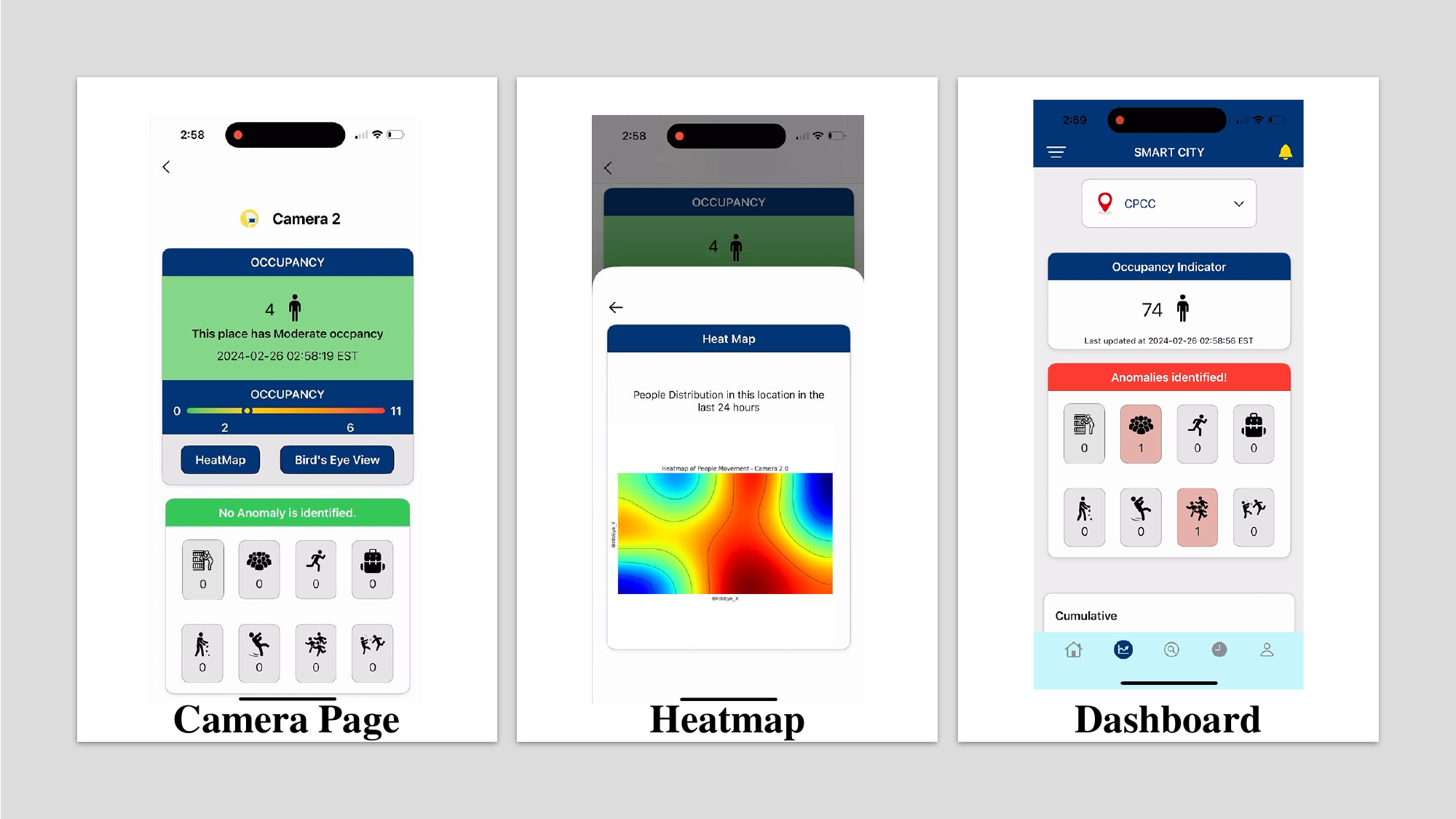}
    \caption{Screenshots from the application demonstration video presented to the respondents, showcasing key features and interface elements.}\label{AppDemo}
\end{figure}

\paragraph{Phase 3: Application Demonstration and Feedback}
The final phase involved a demonstration of the A$^2$VS application interface, presented in Figure~\ref{AppDemo}. This demonstration highlighted the application's features, including user interaction capabilities, data presentation methods, and customization options for end-users. Participants were invited to provide feedback on the application's usability, functionality, and design. They were encouraged to express their preferences, suggest improvements, and describe their vision for how the application could better address their public safety needs.

Phases 2 and 3 were intentionally designed to serve distinct and complementary purposes. The first focused on introducing the underlying system, including its privacy-preserving design and how it differs from conventional surveillance technologies, with the goal of establishing a shared conceptual understanding of what the system captures and how it operates. The second phase shifted to the application layer, demonstrating how users interact with the system, including notification mechanisms, data representation, and operational workflows, to elicit feedback on usability and practical deployment considerations. While participants were generally aware of the existence of such technologies, the demonstrations were included to ensure a consistent baseline of understanding across participants and reduce variation in interpretation. We acknowledge that such demonstrations may introduce some degree of framing; however, they were necessary to ground the discussion in a shared context, and participants were encouraged to engage in open-ended discussions, including raising concerns beyond the demonstrated features.

Throughout the sessions, moderators maintained a neutral stance to encourage open dialogue and ensure all participants had the opportunity to share their thoughts. Discussions were audio-recorded with participant consent to facilitate accurate transcription and analysis. Additionally, participants were provided with brief explanatory materials about the presented technologies to ensure informed discussion.

\subsection{Data Collection Method}

Data collection was conducted using multiple methods to ensure accurate capture of participant insights while minimizing potential data loss. Each focus group session was facilitated by a designated moderator and supported by an assistant, both of whom played essential roles in maintaining the structure and flow of the discussions.

The moderator's role was to guide the conversation, ask predefined and follow-up questions, and ensure balanced participation from all attendees. The assistant actively took notes using pen and paper, recording key points, emerging themes, and moments of significant participant engagement. To ensure a comprehensive record of the sessions, all focus groups were conducted via Zoom with video features disabled to foster a more comfortable and open environment for participants. The audio from each session was captured using high-quality microphones connected directly to a laptop, ensuring clear and accurate sound recording. Additionally, Zoom’s live captioning feature was activated to generate real-time transcripts. This transcription feature facilitated an immediate textual record of the conversation, which was later reviewed and corrected for accuracy.

The combination of audio recordings, real-time transcripts, and assistant notes ensured that no critical insights were overlooked. 
Following each session, the assistant’s notes were cross-referenced with the transcripts to identify any missing details, contextual insights, or participant reactions that may have been lost in the automated transcription process.

\subsection{Data Analysis Approach}

The data collected from our study included both qualitative transcripts from focus groups and quantitative responses from a community survey. To ensure a comprehensive understanding of stakeholder perspectives, we applied distinct but complementary analysis methods for each data type. Below we explain our approaches for analyzing (1) focus group transcripts and (2) survey responses.

\subsubsection{Focus Group Analysis using LLaMA 3.1}

To analyze the qualitative focus group data, we used a hybrid human–LLM-assisted approach. Human researchers were responsible for transcript preparation and validation, while LLaMA 3.1 was used as an assistive tool for identifying candidate themes, recurring topics, and sentiment patterns. Because the focus groups were conducted in person but transcribed through a single Zoom session with video deactivated, the initial Zoom-generated transcript did not automatically distinguish between speakers. Therefore, before applying the model, two researchers manually reviewed the audio recordings, Zoom captions, and assistant notes to correct transcription errors, remove non-substantive conversational content, assign speaker turns, and segment the transcripts into the three focus group phases: general safety perceptions, A$^2$VS technology demonstration, and application interface demonstration. The involvement of two researchers was intended to reduce human error and improve consistency in transcript preparation and speaker attribution.
After this preparation stage, the cleaned and segmented transcripts were analyzed using LLaMA 3.1 8B a large language model developed by Meta AI and released in December 2024 \cite{grattafiori2024llama}, which was downloaded and executed locally using Hugging Face’s transformers library \cite{wolf2019huggingface} and PyTorch \cite{paszke2017automatic}. Running the model locally ensured that participant data remained secure and offline, with no transcript content shared with external servers or cloud services. The model was prompted to identify recurring themes, sub-themes, sentiment orientation, and representative discussion points within each focus group phase and stakeholder group. The LLaMA-generated outputs were not treated as final codes. Instead, they were reviewed by the research team, and compared against the cleaned transcripts and assistant notes to ensure contextual accuracy. In this sense, LLaMA functioned as an analytic support tool rather than a substitute for human qualitative interpretation. The use of LLaMA was intended to improve efficiency and consistency in organizing a large volume of qualitative text while supporting a more systematic review of themes across groups. We selected LLaMA 3.1 because it is an open-weight model that can be executed locally, which aligned with the study’s confidentiality requirements and provided greater transparency and reproducibility than closed, cloud-based LLM systems.

\subsubsection{Survey Data Analysis using Machine Learning}

The survey instrument used in this study was adapted from a validated survey developed by Ardabili et al. (2024) \cite{ardabili2024exploring}. While the original study included descriptive and inferential statistics, we extended the analysis by using machine learning techniques to identify deeper patterns and groupings.

The final dataset contained responses from 410 participants, with demographic data (age, gender, ethnicity, education level) as independent variables, and a variety of Likert-scale and binary responses as dependent variables. This structure made the dataset well-suited for classification tasks. Using Python on Google Colab, we conducted Random Forest Classification \cite{parmar2018review}; An ensemble learning method used to estimate feature importance and predict attitudes toward surveillance and safety technologies. Random Forest is resilient to overfitting and handles mixed data types effectively. All data preparation and analysis were implemented using \texttt{pandas} \cite{mckinney2010data}, \texttt{scikit-learn} \cite{pedregosa2011scikit}, and \texttt{matplotlib} \cite{Hunter:2007} for visualization.

It is important to note that the survey dataset used in this study was fully anonymized at the point of collection, and no personally identifiable information (PII) was collected or stored. The dataset consists exclusively of structured responses (e.g., Likert-scale and categorical variables) and was collected under IRB-approved protocols. As mentioned earlier, the survey dataset is also derived from a previously published and publicly reported study. As such, the use of cloud-based tools such as Google Colab for analysis did not introduce additional privacy risks. This differs from the focus group data, which included conversational transcripts and direct participant expressions, and therefore required stricter data handling procedures, including local processing to preserve confidentiality.

\subsection{Survey Variable Selection}
To ensure a consistent and meaningful integration between quantitative and qualitative findings within the Alignment-Tension-Gap (ATG) framework, we applied a structured variable selection process to the survey data. The goal was to identify variables that directly capture participants’ perceptions of A$^2$VS systems and are conceptually aligned with the themes explored in the focus group discussions.
Variables were included based on two criteria: (1) conceptual relevance to A$^2$VS-specific perceptions, such as perceived effectiveness (e.g., \textit{Effectively\_Address}), trust in system performance (e.g., \textit{90\_Detected}, \textit{75\_Detected}), and attitudes toward technology use (e.g., \textit{Using\_AI}, \textit{Notification}); and (2) empirical relevance, as indicated by their contribution to variation in responses across demographic groups based on Random Forest feature importance analysis. This combined approach ensured that selected variables were both theoretically grounded and empirically informative.
Variables were excluded if they did not directly reflect perceptions of A$^2$VS systems or were not aligned with the focus group discussions. In particular, variables related to the perception of safety such as Violent\_Crime, PublicTransportation, etc.,  or variables related to false positive and false negative scenarios (e.g., \textit{50\_False\_Alarm}, \textit{25\_False\_Alarm}, \textit{50\_Not\_Detected}) were excluded from the ATG analysis. While these variables capture important aspects of system performance trade-offs, they represent hypothetical tolerance thresholds under specific error conditions rather than general perceptions or attitudes toward A$^2$VS systems. As such, they were not consistently reflected in the qualitative discussions and could introduce interpretation bias when integrating across methods.
This selection process allowed us to focus the ATG analysis on variables that are directly comparable with qualitative themes, improving the coherence and interpretability of the mixed-methods integration.

\subsection{Alignement-Tension-Gap Analysis}
To integrate qualitative and quantitative findings, we developed the Alignment–Tension–Gap (ATG) framework. This approach combines cross-group attention (i.e., how widely a theme is discussed across groups) and agreement scores (i.e., consistency of perspectives across groups) to categorize themes into areas of alignment, tension, and gaps.

\subsubsection {Cross-Group Attention and Agreement Score Calculations}

For each theme, we calculated two key metrics: \textit{Cross-Group Attention Score} and \textit{Agreement Score}, which have been previously used to visualize cross-group perspectives in socio-technical research \cite{leins2020data, fiesler2018we}.

Cross-Group Attention Score was defined as the proportion of stakeholder and public groups that expressed a view on a given theme. We treated the public survey as comprising four distinct clusters (based on a Gower-based clustering of perception variables), and combined these with the three stakeholder groups (security personnel, law enforcement officials, and local business owners), yielding seven groups in total. For example, if a theme was reflected in five of these seven groups, it was assigned a score of 0.71. This score captures how widely salient or shared a concern or benefit is, following prior literature \cite{lee2019we, sandvig2014auditing}. Formally, the score is defined as:
\[
\text{Cross-Group Attention Score} = \frac{n\_{\text{groups that discussed the theme}}}{N\_{\text{total groups}}}
\]
where \( n \) represents the number of distinct groups that raised the theme, and \( N \) is the total number of groups (in this case, \( N = 7 \)).

Agreement Score captured the degree of alignment or consensus among groups in their perceptions of a theme. To ensure consistency across qualitative and quantitative sources, we employed a mixed-methods approach. For the focus group data, agreement was assessed based on thematic convergence across the three stakeholder groups. If groups expressed comparable sentiments (e.g., all supportive or all critical), a high agreement score was assigned; divergent or contradictory views yielded lower scores. This approach aligns with thematic consensus assessment in qualitative research \cite{braun2006using, hill2005consensual}.

For the public survey clusters, agreement was quantified using the standard deviation of Likert-scale responses (5-point scale) across clusters for items linked to each theme.These Likert items reflected various judgment types perceived agreement, concern, and perceived importance each recoded to a common agreement frame. For concern items, higher levels of concern were treated as stronger agreement on the existence of a risk or issue. For importance items, higher perceived importance indicated agreement on the relevance of a theme. Lower standard deviation indicated greater agreement. We then normalized each standard deviation score into a 0–1 agreement scale using min-max normalization:
\[
\text{Agreement Score} = 1 - \frac{\sigma\_t - \min(\sigma)}{\max(\sigma) - \min(\sigma)}
\]
where \( \sigma\_t \) is the standard deviation of Likert responses for theme \( t \), and \( \min(\sigma) \), \( \max(\sigma) \) are the minimum and maximum standard deviations across all themes. Higher Agreement Scores thus reflect stronger consensus among groups \cite{gebru2021datasheets, gilman2022ethics, creswell2017research}.

\subsection{Validity and Reliability}
To ensure the validity and reliability of the findings, several strategies were employed throughout the research process. Data triangulation was achieved by combining multiple data sources, including session transcripts, assistant notes, and observations, to capture comprehensive insights. Mannually cleaning the dataset while using LLM for automated keyword detection and thematic analysis enhanced the rigor of the analysis and minimizing potential researcher bias. Additionally, the transcripts underwent a thorough review and cleaning process to correct errors, assign speaker labels, and structure the content based on the focus group phases. 

To enhance reliability, the coding framework was developed iteratively. Two researchers independently coded sample sections of the data to align on a consistent approach, with discrepancies resolved through discussion. Peer debriefing sessions were conducted to review emerging themes and interpretations, ensuring the analysis remained grounded in participant insights. While full member checking was not conducted, key findings were summarized and presented to select participants to confirm alignment with their views. 

\subsection{Ethical Consideration}
This study was conducted in accordance with established ethical guidelines for research involving human participants. Ethical approval was obtained from the Institutional Review Board (IRB) prior to data collection\footnote{To maintain the integrity of the double-blind review process, the IRB approval reference number will be provided upon acceptance of the paper.}. All participants were informed about the study's objectives, data handling procedures, and their right to withdraw at any time. Informed consent was obtained from all participants before their involvement in the focus group sessions.

\section{Results} \label{result}
In this section, we present the results of our study in two parts: the thematic and sentiment analysis of the focus group discussions, followed by the statistical analysis of the community survey. The first subsection details the themes and sentiments that emerged from the focus group sessions. The second subsection presents findings from the survey data, including results from the random forest and cluster analyses.

\subsection{Focus Group}
This subsection presents a structured thematic analysis of stakeholder perceptions across three key focus group discussion segments: the general discussion on public safety and surveillance, the technology-enabled video solution, and the application interface demonstration. Each table summarizes themes and sub-themes derived from the qualitative data, followed by a detailed interpretation of stakeholders' concerns, expectations, and perceived value.

\subsubsection{General Perceptions of Surveillance and Safety}

Table~\ref{tab:general} presents the main themes that emerged during the general discussion on surveillance and public safety across the three stakeholder groups.

\input{Tables/General-Section}

Law enforcement officials mostly talked about the \textit{perceived usefulness} of surveillance systems, saying that they help with situational awareness and are valuable both in real-time and after an incident, especially for investigations. Still, they also pointed to several \textit{system limitations}, such as unclear video quality, not enough storage (e.g., videos only saved for two weeks), and systems that are either outdated or not well integrated. They expressed interest in \textit{advanced technology needs} like facial recognition, license plate readers, and tools that use AI to describe what's happening in the footage. From an operational perspective, they said that cameras are mostly used in a reactive way, not monitored live most of the time, and that they don’t always have enough staff for active monitoring. Their views on ethics showed general support for public surveillance, though there were mixed opinions about privacy and profiling, with many not seeing profiling as a major issue.

Local business owners also found the cameras useful. Under the theme of \textit{perceived usefulness}, they mentioned feeling more comfortable and having peace of mind. They said the footage helps in investigating theft and watching over staff or operations. But there were also \textit{privacy and ethical concerns}, especially about how customers might feel watched and how staff might feel uncomfortable being under surveillance. They talked about real \textit{operational use cases}, like checking what happened during incidents, understanding foot traffic, and working together with market security. They also pointed out some \textit{limitations and feature needs}, including wanting higher-quality video, better coverage, and more trust and transparency around who can access the footage.

Security personnel shared similar concerns. Under \textit{system limitations}, they noted poor video quality, not enough camera coverage, and limited data retention. Even so, they saw \textit{perceived benefits}, such as helping dispatchers with real-time information and improving safety around campuses. When looking ahead, they had a few \textit{future feature requests}, including AI tagging, broader coverage with multiple camera angles, and better integration with tools used by officers. Operationally, they described some constraints, like gaps in real-time coverage and the need for a better notification system to support dispatch teams.
  
Across all three groups, there was agreement that surveillance systems are helpful, especially for incident review and operational support. However, each group had its own priorities: law enforcement focused more on investigative value and advanced tools, business owners were more concerned with privacy and customer comfort, and security personnel emphasized dispatch coordination and system coverage. All groups mentioned system limitations and pointed out areas where the technology needs improvement.

\subsubsection{Stakeholder Reactions to A$^2$VS}

\input{Tables/Tech-Section}

Table~\ref{tab:tech_themes} summarizes the feedback from each group during the demo of the AI-powered video technology. 

Security personnel mainly saw the system as useful. Under \textit{perceived usefulness}, they said it can help reduce their workload, improve monitoring, and support faster responses. They also emphasized the need for \textit{contextual adaptability}, meaning the system should be trained to detect anomalies specific to their environment and include human review when needed. They talked about \textit{implementation challenges}, such as concerns for getting too many notifications, not having enough staff to handle them, and needing a better way to prioritize alerts. Ethical concerns were also mentioned, especially around how much AI should decide versus a human, and how to protect people’s privacy.

Local business owners also found the technology helpful. Under \textit{perceived usefulness}, they liked real-time theft detection and the idea of non-intrusive alerts that don’t interrupt business. They talked about how the system could keep improving over time through a \textit{feedback loop}, where it learns what normal behavior looks like in their store. Still, they raised important \textit{ethical concerns}, including worries about who controls the footage, whether people could stay anonymous, and how AI decisions compare to human judgment. They also brought up \textit{ambiguity in use}, especially around unclear definitions of “problematic” behavior and the need for more transparency on how the system works.

Law enforcement officials focused on how the system could make their work more efficient. Under \textit{operational value}, they mentioned that alerts could reduce the time spent manually watching cameras. They also wanted more \textit{flexibility and control}, like choosing how alerts are routed or setting different levels of response depending on the situation. But they had serious \textit{ethical and legal concerns}, such as who is responsible when alerts are missed, how to manage real-time triage, and what kind of legal risks or paperwork the system might create. Finally, they highlighted some \textit{implementation needs}, such as filtering out less important notifications and adjusting the system based on the type of call or context.
 
All three groups saw value in the AI technology and its potential to improve safety and efficiency. However, they had different concerns. Security personnel focused on daily monitoring and staff workload. Business owners paid closer attention to privacy, data ownership, and how the AI defines behavior. Law enforcement emphasized legal risks and the need for control and customization. Despite these differences, every group stressed the importance of making the system adaptable, manageable, and ethically responsible.

\subsubsection{Stakeholder Reactions to the Application Interface}

Table~\ref{tab:themes_subthemes_tech} shows the themes that came up during the demonstration of the user-facing application used to view and respond to alerts.

Law enforcement officials focused on how the app could help in live situations. Under \textit{real-time anomaly detection}, they mentioned detecting things like gunshots, running, and fighting, and the need to prioritize alerts based on threat level. They also wanted more \textit{operational flexibility and oversight}, including control over who receives alerts, different access levels, and tools like facial recognition. They talked about the app’s \textit{scalability and context sensitivity}, pointing out that it needs to work across different departments and settings, like jails or public events, and adapt to weekends or high-traffic times.

\input{Tables/Appthemes}

Local business owners viewed the app more through a business lens. Under \textit{business insights and optimization}, they were interested in how the app could track customer movement, support cross-promotions, and provide foot traffic data. They also saw potential for improving \textit{operational efficiency and accessibility}, such as coordinating deliveries. Like in the tech discussion, they valued \textit{anomaly detection for retail}, including alerts for shoplifting and spotting things like missing tip jars or suspicious behavior.

Security personnel were interested in how the app could be tailored to their needs. They appreciated \textit{customizable notifications and zones}, with options for campus-specific settings and access controls. Under \textit{threat level identification}, they wanted alerts to prioritize high-risk incidents, like an armed assailant. They also highlighted the need for \textit{training, usability, and control}, saying that dispatchers and officers would need proper training and clear rules about who can use or modify the app.

While all groups saw the app as a helpful tool, their interests reflected their roles. Law enforcement focused on threat detection and control, business owners on insights and customer flow, and security personnel on flexibility and day-to-day usability. A common theme across all groups was the need for customization, whether in notifications, access levels, or settings. Each group also raised practical needs like training, accessibility, and data handling, that should be considered in future designs.

Overall, this thematic analysis underscores both the common and diverging priorities across stakeholder groups. While all groups recognized the value of A$^2$VS for safety and operations, their unique roles shaped how they perceived technological needs, ethical boundaries, and implementation challenges.

\subsubsection{Technology and Application Sentiment Analysis}

In addition to thematic analysis, sentiment analysis was conducted to provide a high-level characterization of participant responses (e.g., positive, neutral, or negative) toward the technology and its application. This analysis was performed using the same LLaMA-based pipeline by prompting the model to classify sentiment at the statement level. The purpose of this step was not to replace qualitative interpretation, but to complement it by providing a structured overview of general attitudes across discussions.

\begin{figure}
    \centering
    \includegraphics[width=1\linewidth, trim=60 52 60 60, clip]{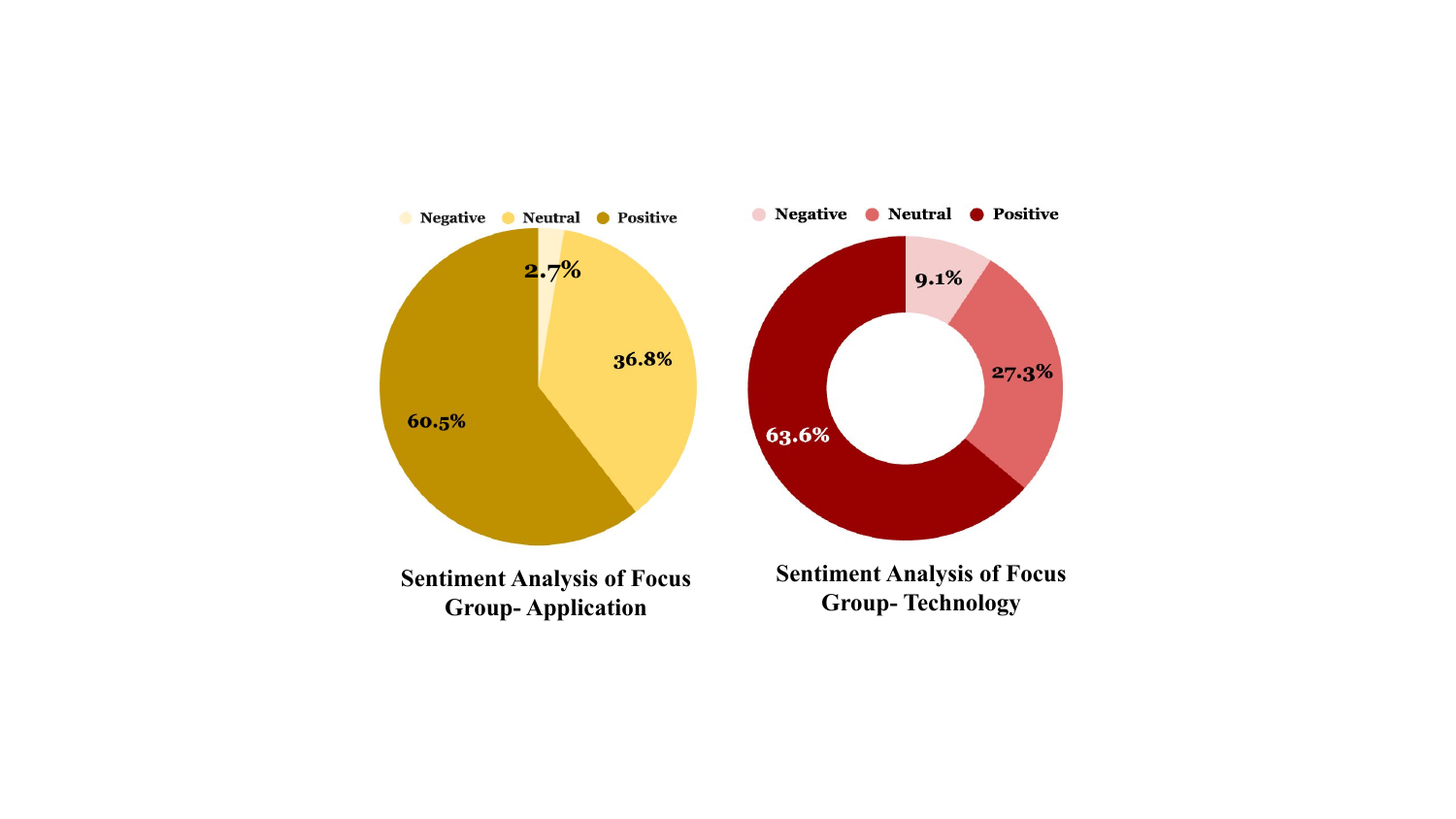}
    \vspace{-2cm}
    \caption{Results of sentiment analysis for technology and the application}\label{Sentiment}
\end{figure}

Figure \ref{Sentiment} presents the results of the sentiment analysis for the Technology and Application sections of the focus group discussions. As shown, the majority of the comments in both sections were positive, with a notable portion expressing neutral sentiments. Negative sentiments were minimal in both sections, suggesting that participants generally responded with openness or cautious optimism toward the A$^2$VS and applications presented. 

This pattern supports the themes we observed in the qualitative analysis while concerns were raised, especially around implementation and ethics, most stakeholders focused on functionality, usefulness, and practical improvements. The relatively low rate of negative sentiment also aligns with participants’ interest in learning more and engaging with these tools in real-world settings.

\subsection{Survey Results}
Ardabili et al. \cite{ardabili2024exploring} explored the public's perception of video surveillance by surveying 410 participants. In this paper they focused on the descriptive statistics and the inferential analysis of the set of independent variables (demographic information) on a set of dependent variables. Given the similarity of the research goals, the survey instruments, and the dataset they provided, we leveraged these findings to conduct more in-depth analysis on the dataset to gain broader understanding of the stakeholders as well as adding validity and reliability to our study by following a mixed-method approach. 

The survey instrument used in this study was adapted from a previously validated and published survey \cite{ardabili2024exploring}. 
To ensure clarity, we explicitly describe the structure of the survey, which includes sections on public safety concerns (e.g., vandalism, violent crime), perceptions of existing surveillance technologies, and attitudes toward AI-driven surveillance systems, including trust under different detection and false alarm scenarios. For example, variables such as ``90\_Detected'' and ``75\_Detected'' represent respondents' willingness to trust the system under different detection accuracy thresholds, while ``Effectively\_address'' reflects perceived effectiveness of law enforcement in addressing safety issues. To aid interpretation, variables shown in Figure \ref{fig:RF}  correspond to specific survey items. Contextual variables such as ``Vandalism'' capture general safety concerns, while variables such as ``Tech\_Beneficial,'' ``Notification,'' and detection threshold variables directly relate to A\textsuperscript{2}VS system perceptions. Variables included in the clustering analysis were selected based on their relevance to key perception dimensions of A\textsuperscript{2}VS systems, including perceived effectiveness, privacy concerns, trust, and acceptance of AI-enabled surveillance. These variables were derived from Likert-scale and binary survey items within the validated survey instrument.

As explained earlier in Section \ref{Method}, we employed random forest and cluster analysis methods. In this subsection we will provide details and insights gained from these two methods. 

\subsubsection{Random Forest} 
\begin{figure}[H]
    \centering
    \includegraphics[width=\textwidth, trim=60 0 60 0, clip]{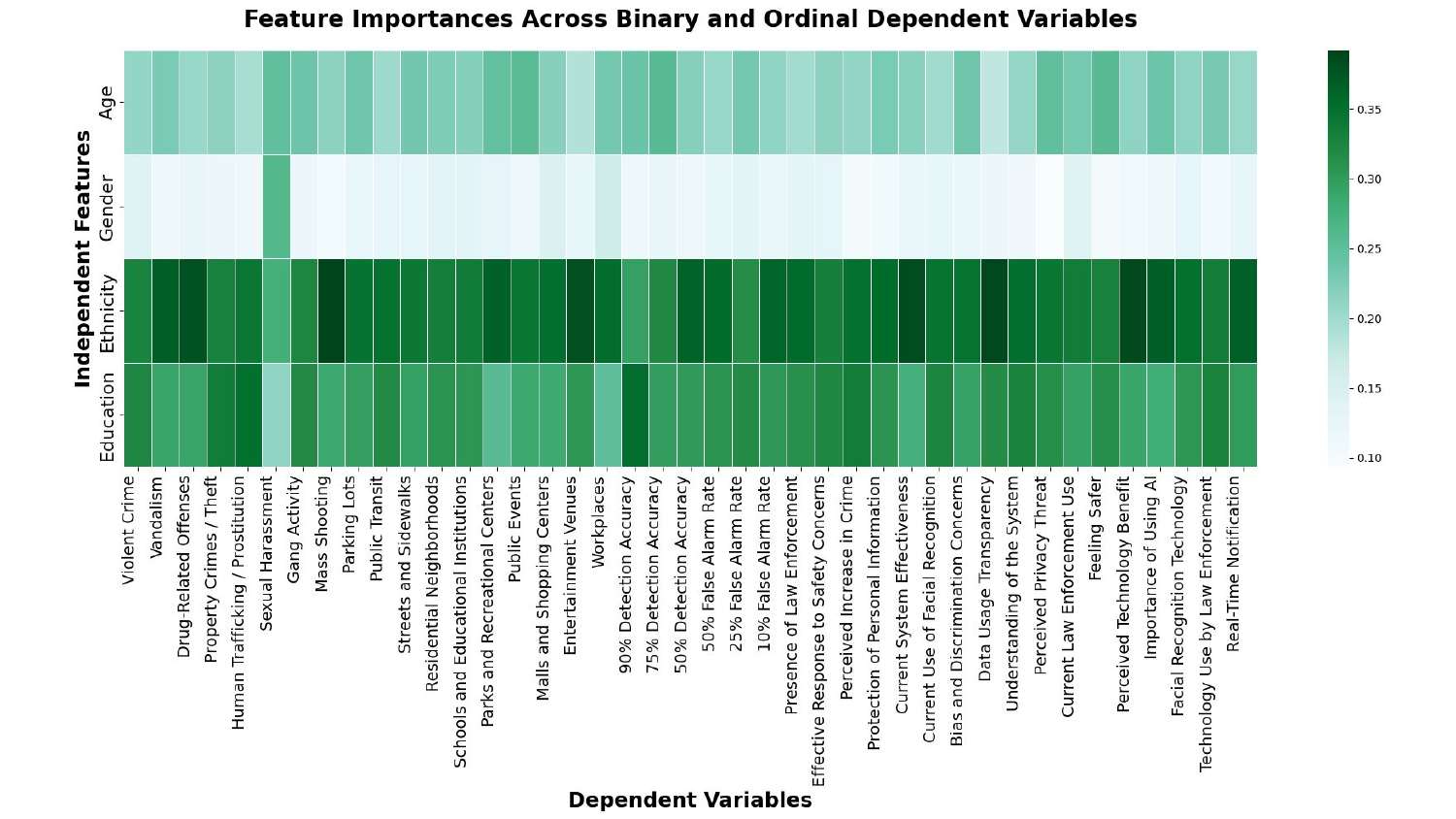}
    \caption{Feature Importance Across all Variables.}
    \label{fig:RF}
\end{figure}

Random Forest allows us to assess the relative importance of each predictor across different dependent variables. This approach helps identify which predictors matter most within related areas, which is especially useful for shaping policy agendas based on demographic characteristics. Figure \ref{fig:RF} shows the most important features across all variables, darker green indicates higher importance, while lighter green indicates lower importance.

While ethnicity and education are important features across nearly all variables, the results also show that age plays a key role in several areas such as streets and sidewalks, residential neighborhoods, public events, parks and recreational centers, gang activities, and overall feelings of safety. This suggests that age is a meaningful predictor of trust in surveillance technology. Therefore, when making decisions about deploying A$^2$VS systems in public spaces, especially in neighborhoods known for gang activity, age distribution of the residents should also be taken into account.

Overall, the consistent importance of education and ethnicity across variables suggests that both factors play a key role in shaping cultural norms within communities. These norms influence how people perceive and respond to technologies like surveillance systems. As Hofstede (2001) highlights, cultural dimensions deeply affect attitudes, behaviors, and trust in different institutions such as technology \cite{hofstede2001culture}. Therefore, deploying A$^2$VS systems requires a careful and context-sensitive understanding of the cultural norms present in the communities where these systems are introduced.

\section{Discussion} \label{discuss}
\subsection{Synthesis of Survey and Focus Group Findings}
As described in the Methodology section, we applied the ATG framework to synthesize public and stakeholder perceptions of AI-enabled surveillance systems, we adopted an integrated analysis approach grounded in ATG mapping to examine Alignment, Tension, and Gaps across key themes. This involved combining qualitative insights from focus groups and quantitative data from the survey to identify consensus and divergence patterns across participant groups. We note that the survey (August 2023) and focus groups (June 2025) were conducted at different points in time. As such, evolving technological developments, public discourse, and regulatory dynamics may have shaped participants’ perceptions differently across these two data sources, and findings should be interpreted with this temporal context in mind.

\begin{figure}[H]
    \centering
    \includegraphics[width=1\linewidth, trim=170 0 120 0, clip]{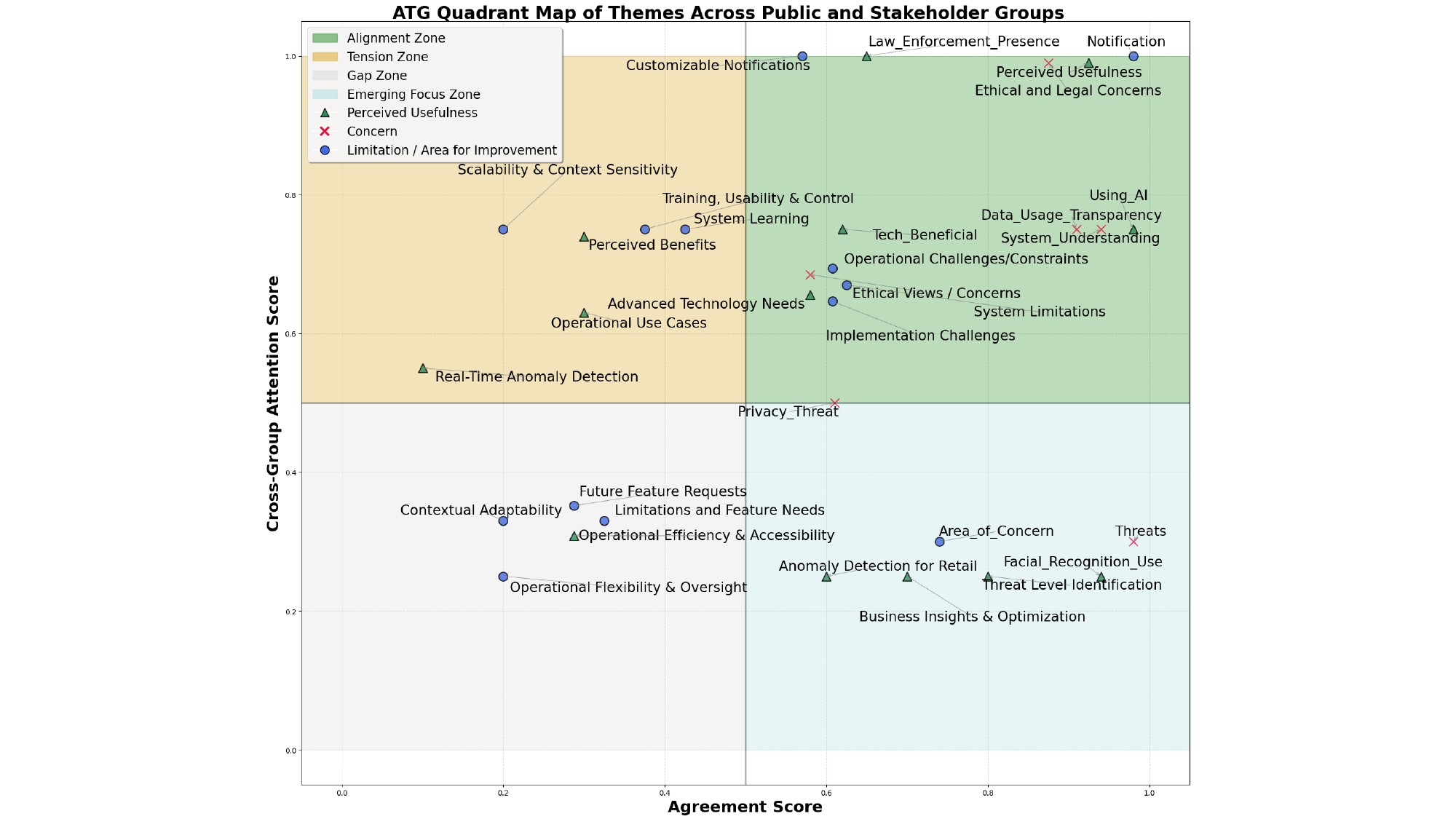}
    \caption{Alignment, Tension, and Gaps (ATG) in Stakeholder Perceptions of A$^2$VS. The UpSet plot reveals overlapping concerns and unique issues across the public and immediate users (law enforcement, business owners, and security personnel)}
    \label{fig:atg} 
\end{figure}

Additionally, we acknowledge that the focus groups did not include general community members or affected public groups. As such, the qualitative findings primarily reflect the perspectives of institutional implementors and immediate users. While these insights are critical for understanding real-world deployment, operational constraints, and governance considerations, they do not fully capture community-level concerns. These broader public perspectives are instead reflected in the survey component of this study. Future research should incorporate direct engagement with community groups to provide a more comprehensive assessment of societal impacts.

\subsubsection*{Categorization of Themes}

Each theme was categorized under one of three analytical frames: Perceived Usefulness, Concerns, or Limitations/Areas for Improvement. These categories emerged inductively from the qualitative coding framework as well as from analyzing the technology-related questions in the survey. This flexible categorization reflects approaches to stakeholder analysis and public engagement in responsible AI research \cite{mittelstadt2016ethics, whittaker2018ai}.

\subsubsection*{The Four Zones of ATG Mapping}

To visualize the degree of resonance across groups, we plotted each theme on a two-dimensional plane with Cross-group attention score (Y-axis) and Agreement Score (X-axis). This resulted in four interpretive zones:

\begin{itemize}
  \item \textbf{Alignment Zone (top right)}: Themes with high coverage and high agreement. These represent shared priorities or broadly accepted insights. Examples include \textit{Perceived Usefulness}, \textit{Ethical concerns}, and \textit{Notification} \cite{grosz2019principled, rahwan2018society}.
  
  \item \textbf{Tension Zone (top left)}: Themes widely mentioned but marked by low agreement—indicating contested or controversial perceptions. For instance, \textit{Privacy Threat} and \textit{System Understanding} reflected public-stakeholder disagreement despite being broadly discussed \cite{binns2018fairness, eubanks2018automating}.
  
  \item \textbf{Emerging Focus Zone (bottom right)}: Themes with high agreement but low visibility—often representing growing interest or future areas for development. \textit{Threat Level Identification} and \textit{Business Insights \& Optimization} fell into this quadrant.
  
  \item \textbf{Gap Zone (bottom left)}: Themes with low agreement and low coverage, reflecting fragmented or unclear salience. These are important to monitor but currently lack coherence or emphasis across groups.
\end{itemize}

Figure~\ref{fig:atg} presents the ATG quadrant map. Each theme is plotted using a distinct shape to indicate its category: triangles for perceived usefulness, crosses for concerns, and circles for limitations or areas for improvement. The background zones are color-coded for interpretability: light green for alignment, light red for gaps, light yellow for tension, and light blue for emerging focus. Due to space constraints and to improve the readability of the ATG map, abbreviated labels were used in Figure ~\ref{fig:atg}. Table~\ref{tab:ATG_variables} provides the full names and descriptions of all survey variables and qualitative themes included in the map.

\input{Tables/Variables}

The ATG mapping framework offers a structured way to interpret where stakeholder and public perceptions of A$^2$VS align, diverge, or remain underdeveloped, each with different policy implications. Alignment Zone themes, such as notifications, system limitations, data usage transparency, and privacy threats, reflect broad agreement across groups. These areas are ideal for immediate policy action such as mandating user notifications, improving public-facing transparency about data handling, and clearly communicating system constraints. By contrast, the Tension Zone highlights widely discussed yet divisive themes, making it especially critical for policymaking. Issues like scalability, system learning, operational use cases, and real-time anomaly detection often reflect competing priorities: for instance, law enforcement may value rapid anomaly detection, while local businesses or community members may worry about false positives, biased outcomes, or system overreach. These tensions point to the need for clearer operational boundaries, adaptive use policies, and investment in explainable AI features that can foster trust and accountability. Themes in the Emerging Focus Zone such as business insights and threat-level identification, show early signs of agreement but remain low in visibility. These areas may benefit from pilot programs or early-stage policy development to shape responsible innovation. Meanwhile, Gap Zone themes like contextual adaptability, future feature requests, and operational flexibility show fragmented attention and low agreement, which require further exploration through stakeholder engagement and iterative design processes.

Taken together, the ATG analysis demonstrates that stakeholder disagreement is not uniformly distributed across all aspects of A$^2$VS. Rather, participants consistently distinguished between the underlying value of the technology and the conditions under which it should be deployed. Features that directly supported transparency, usability, and day-to-day operations generally occupied the Alignment Zone, indicating broad acceptance across stakeholder groups. In contrast, themes involving autonomous decision-making, operational scope, scalability, and real-time intervention clustered within the Tension Zone, suggesting that disagreement stems less from opposition to AI itself than from uncertainty regarding the appropriate boundaries of its authority and use.

This distinction has important implications for responsible AI governance. The findings suggest that public acceptance of A$^2$VS is unlikely to depend solely on improvements in technical performance, but rather on governance mechanisms that clearly define how the technology operates, who remains accountable for decisions, and under what circumstances automated recommendations should influence public safety actions. In other words, trust appears to be shaped not only by what the system can do, but by the institutional safeguards surrounding its deployment.

Furthermore, the distribution of themes across the four ATG zones illustrates the value of combining stakeholder perspectives with broader public opinion. While immediate users emphasized operational effectiveness and deployment considerations, the public survey highlighted concerns surrounding transparency, privacy, and ethical use. Examining these perspectives jointly provides a more comprehensive understanding of where consensus already exists and where additional stakeholder engagement, iterative system design, or policy development is needed before broader implementation. Rather than treating stakeholder disagreement as a barrier, the ATG framework helps identify where governance efforts can most effectively strengthen public trust while supporting responsible innovation.

\subsection{Policy Implications}

The findings of this study suggest that the principal policy challenge surrounding AI-Assisted Video Surveillance Systems (A$^2$VS) is not whether these technologies should be deployed, but rather how they should be governed. Across both the public survey and the focus groups, participants broadly acknowledged the potential value of A$^2$VS for improving public safety while simultaneously expressing concerns regarding transparency, privacy, accountability, and operational boundaries. The ATG framework further demonstrates that stakeholder consensus is concentrated around themes such as system usefulness, notifications, and data transparency, whereas disagreement emerges primarily around real-time anomaly detection, scalability, and operational deployment. These findings indicate that the successful adoption of A$^2$VS depends not only on technological performance but also on governance structures capable of balancing innovation with public trust and civil liberties.

The observed pattern of alignment and tension also highlights a broader challenge within the American governance structure. While participants generally supported the use of AI to enhance public safety, they consistently emphasized the need for transparency, clear operational boundaries, and accountability mechanisms. In the absence of federal coordination, however, local and state governments will likely continue to implement and regulate A$^2$VS systems differently. Differences in political priorities, available resources, and regulatory standards may produce inconsistent deployment practices and unequal protections for citizens. Consequently, a fragmented regulatory landscape risks creating substantial variation in civil liberties protections, system transparency, and public safety outcomes across jurisdictions.

This challenge is further amplified by the technical characteristics of modern A$^2$VS systems. Their reliance on cloud computing, distributed data processing, and real-time interoperability extends well beyond local or state jurisdictions. A surveillance event may originate in one municipality, be processed on servers located in another state, and be analyzed using AI models trained on nationally or globally distributed datasets. Such interconnected infrastructures are inherently difficult to regulate through isolated local policies. Our findings, particularly the strong emphasis on transparency and responsible data use, suggest that inconsistent regulatory requirements would not only create uncertainty for system developers and public agencies but could also undermine public trust in these technologies.

The broad agreement observed around transparency, notifications, and responsible data handling provides a strong empirical foundation for establishing national governance standards. Congress should therefore enact legislation establishing uniform federal baselines for the deployment of AI-driven public safety technologies. Such legislation should require that AI systems deployed by public agencies, or through public-private partnerships, be registered within a national database administered by an organization such as the National Institute of Standards and Technology (NIST) or the Department of Justice. This registry should document each system's capabilities, operational jurisdiction, data retention policies, auditing procedures, and governance mechanisms. In parallel, NIST should establish mandatory technical standards addressing algorithmic accuracy, interoperability, false alert rates, explainability, and auditability. These standards would ensure that AI systems satisfy minimum technical and ethical requirements regardless of where they are deployed while preventing weaker state regulations from reducing baseline civil rights protections.

Similarly, the prominence of privacy, data transparency, and ethical concerns across both the Alignment and Tension Zones demonstrates that civil liberties must remain central to any national regulatory framework. Federal legislation should establish common protections governing the use of AI-assisted surveillance technologies. These protections should include public notification requirements, the right for individuals to access records involving false alerts or misidentification, and strict limitations on biometric identification or facial recognition without judicial authorization. Consistent with participants' concerns regarding accountability and system oversight, real-time facial recognition in public spaces should remain prohibited except under narrowly defined critical circumstances accompanied by judicial approval. In addition, an independent oversight body should be established to investigate misuse, evaluate citizen complaints, conduct regular audits, and publish transparent reports on AI system deployments. Such institutional oversight would strengthen public confidence while reducing the risk of discriminatory or unaccountable surveillance practices.

Finally, the Emerging Focus and Gap Zones reveal that several promising applications of A$^2$VS, including business intelligence, contextual adaptability, and operational flexibility, have not yet reached sufficient stakeholder maturity to justify standardized deployment. Rather than restricting innovation, these findings support a policy approach that encourages responsible experimentation under common federal safeguards. Congress should establish a Public Safety AI Innovation Grant Program to support municipalities that conduct third-party audits, incorporate community participation into system design, and demonstrate compliance with national governance standards. Similarly, federal agencies should develop model ordinances, procurement guidance, and open-source governance toolkits to assist local governments in implementing A$^2$VS responsibly. Prior to receiving federal funding, jurisdictions should also complete a technology impact assessment evaluating potential consequences for privacy, equity, transparency, and civil rights.

Collectively, the empirical findings of this study support the need for a coordinated national governance framework that combines consistent federal safeguards with sufficient flexibility for responsible local implementation. The results demonstrate that stakeholders do not reject AI-assisted surveillance technologies outright; rather, they seek governance mechanisms that ensure transparency, accountability, and responsible deployment. By establishing common technical standards, embedding civil rights protections, and enabling responsible innovation within a unified regulatory framework, Congress and the executive branch can help ensure that A$^2$VS systems evolve as trustworthy public safety tools while minimizing the risks of inequity, fragmented governance, and technological overreach.

\section{Acknowledgment} 
 
This work was supported by the National Science Foundation (NSF) [grant number 2329816].

\bibliographystyle{elsarticle-num} 
\bibliography{cas-refs}





\end{document}

%% file: Tables/Demographics.tex
\begin{table}[h!]
\centering
\caption{Demographic information of the participants in the focus group study}
\label{desc}
\resizebox{\textwidth}{!}{%
\begin{tabular}{m{3cm} m{6cm} m{3cm} m{3cm}} 
\toprule
\multicolumn{1}{c}{\textbf{Demographic}} & 
\textbf{Category/Group} & 
\multicolumn{1}{c}{\textbf{Frequency Count}} & 
\multicolumn{1}{c}{\textbf{Proportion (\%)}} \\
\midrule
\multirow{3}{*}{\centering Age Ranges} & 18--34 & 8 & 38.1\% \\
& 35--49 & 8 & 38.1\% \\
& 50--64 & 5 & 23.8\% \\
\midrule
\multirow{3}{*}{\centering Gender} & Female & 9 & 42.9\% \\
& Male & 9 & 42.9\% \\
& Other & 3 & 14.2\% \\
\midrule
\multirow{4}{*}{\centering Race} & White/Caucasian & 8 & 38.1\% \\
& African American/Black & 9 & 42.9\% \\
& Asian & 2 & 9.5\% \\
& Mixed and Other & 2 & 9.5\% \\
\midrule
\multirow{4}{*}{\centering Educational Level} & Master's Degree or Higher & 3 & 14.3\% \\
& Bachelor's Degree & 10 & 47.6\% \\
& Some College or Associate Degree & 6 & 28.6\% \\
& High School or Less & 2 & 9.5\% \\
\bottomrule
\end{tabular}
}
\end{table}

%% file: Tables/General-Section.tex
\begin{table}[!htbp]
\caption{Themes and Sub-Themes from General Section by Stakeholder Group}
\label{tab:general}
\centering
\footnotesize  
\renewcommand{\arraystretch}{1.1}  
\renewcommand{\tabcolsep}{6pt}  
\setlength{\parskip}{0pt}  
\begin{tabular}{>{\raggedright\arraybackslash}p{3.5cm} >{\raggedright\arraybackslash}p{3.8cm} >{\raggedright\arraybackslash}p{7.2cm}}
\toprule
\textbf{Group} & \textbf{Theme} & \textbf{Sub-Themes} \\
\midrule
\multirow{5}{3.5cm}{\textbf{Law Enforcement Officials}} 
& Perceived Usefulness & Provides situational awareness, supports real-time and retrospective analysis, helpful in incident investigation \\
\cmidrule(lr){2-3}
& System Limitations & Limited video clarity, insufficient storage (e.g., 2-week retention), outdated or non-integrated systems \\
\cmidrule(lr){2-3}
& Advanced Technology Needs & Desire for facial recognition, need for license plate readers, support for AI-powered descriptive tagging \\
\cmidrule(lr){2-3}
& Operational Challenges & Reactive use of cameras, gaps in real-time monitoring, staffing limitations for live monitoring \\
\cmidrule(lr){2-3}
& Ethical Views & Support for public surveillance, diverse opinions on privacy and profiling, general resistance to profiling concerns \\
\midrule
\multirow{4}{3.5cm}{\textbf{Local Business Owners}} 
& Perceived Usefulness & Peace of mind and comfort, helps in investigating theft or incidents, facilitates business operations and staff oversight \\
\cmidrule(lr){2-3}
& Privacy and Ethical Concerns & Customers feel watched, staff discomfort with being surveilled, concern over visibility and use of footage \\
\cmidrule(lr){2-3}
& Operational Use Cases & Reviewing incidents, foot traffic analysis, coordination with market security \\
\cmidrule(lr){2-3}
& Limitations and Feature Needs & Desire for better camera quality and audio, calls for increased coverage, need for trust and transparency on access \\
\midrule
\multirow{4}{3.5cm}{\textbf{Security Personnel}} 
& System Limitations & Insufficient coverage, low video quality, short data retention period \\
\cmidrule(lr){2-3}
& Perceived Benefits & Helps dispatch with real-time info, supports campus safety, positive impact despite limitations \\
\cmidrule(lr){2-3}
& Future Feature Requests & AI-assisted tagging and alerts, wider coverage (satellite, multi-angle), integration with officer tools \\
\cmidrule(lr){2-3}
& Operational Constraints & Dispatchers monitor feeds, gaps in real-time coverage, need for improved notification system \\
\bottomrule
\end{tabular}
\end{table}

%% file: Tables/Tech-Section.tex
\begin{table}[!htbp]
\caption{Themes and Sub-Themes from Technology Discussion by Stakeholder Group}
\label{tab:tech_themes}
\centering
\footnotesize  
\renewcommand{\arraystretch}{1.1}  
\renewcommand{\tabcolsep}{6pt}  
\setlength{\parskip}{0pt}  
\begin{tabular}{>{\raggedright\arraybackslash}p{3.5cm} >{\raggedright\arraybackslash}p{3.8cm} >{\raggedright\arraybackslash}p{7.2cm}}
\toprule
\textbf{Group} & \textbf{Theme} & \textbf{Sub-Themes} \\
\midrule
\multirow{4}{3.5cm}{\textbf{Security Personnel}} 
& Perceived Usefulness & Efficiency in monitoring, timely alerts, enhanced safety, reduced staff burden \\
\cmidrule(lr){2-3}
& Contextual Adaptability & Environment-specific anomaly training, human-in-the-loop validation, role-specific thresholds \\
\cmidrule(lr){2-3}
& Implementation Challenges & Notification overload, staffing constraints, priority classification needs \\
\cmidrule(lr){2-3}
& Ethical Concerns & AI vs human judgment, privacy safeguards, clarifying system decision boundaries \\
\midrule
\multirow{4}{3.5cm}{\textbf{Local Business Owners}} 
& Perceived Usefulness & Real-time detection of theft, non-intrusive alerts, support for operations and customer safety \\
\cmidrule(lr){2-3}
& System Learning & Feedback loop for anomaly refinement, normal behavior modeling, continuous system training \\
\cmidrule(lr){2-3}
& Ethical Concerns & Anonymity vs live view access, trust in AI framing vs human interpretation, ownership of surveillance data \\
\cmidrule(lr){2-3}
& Ambiguity in Use & Vague behavioral definitions, bias in defining "problematic" presence, need for clearer implementation purpose \\
\midrule
\multirow{4}{3.5cm}{\textbf{Law Enforcement Officials}} 
& Operational Value & Reduced camera monitoring, alert-driven response, integration with CAT system \\
\cmidrule(lr){2-3}
& Flexibility and Control & Custom alert routing, field vs dispatch access, tiered response prioritization \\
\cmidrule(lr){2-3}
& Ethical and Legal Concerns & Responsibility for missed alerts, real-time triage capacity, liability risks and documentation burdens \\
\cmidrule(lr){2-3}
& Implementation Needs & Call classification system, notification filtering, context-sensitive customization \\
\bottomrule
\end{tabular}
\end{table}

%% file: Tables/Appthemes.tex
\begin{table}[!htbp]
\caption{Themes and Sub-Themes for Application Section by Stakeholder Group}
\label{tab:themes_subthemes_tech}
\centering
\footnotesize  
\renewcommand{\arraystretch}{1.1}  
\renewcommand{\tabcolsep}{6pt}  
\setlength{\parskip}{0pt}  
\begin{tabular}{>{\raggedright\arraybackslash}p{3.5cm} >{\raggedright\arraybackslash}p{3.8cm} >{\raggedright\arraybackslash}p{7.2cm}}
\toprule
\textbf{Group} & \textbf{Theme} & \textbf{Sub-Themes} \\
\midrule
\multirow{3}{3.5cm}{\textbf{Law Enforcement Officials}} 
& Real-Time Anomaly Detection & Gunshot detection, running/fighting detection, anomaly prioritization \\
\cmidrule(lr){2-3}
& Operational Flexibility \& Oversight & Customizable notifications, multi-level access, facial recognition \& redaction \\
\cmidrule(lr){2-3}
& Scalability \& Context Sensitivity & Use in jails/detention, weekend/event adaptability, department-specific needs \\
\midrule
\multirow{3}{3.5cm}{\textbf{Local Business Owners}} 
& Business Insights \& Optimization & Foot traffic analysis, cross-promotion opportunities, customer movement tracking \\
\cmidrule(lr){2-3}
& Operational Efficiency \& Accessibility & Delivery/pickup coordination, ADA/accessibility evaluation, flow optimization \\
\cmidrule(lr){2-3}
& Anomaly Detection for Retail & Shoplifting alerts, object detection (tip jars, boxes), suspicious behavior tracking \\
\midrule
\multirow{3}{3.5cm}{\textbf{Security Personnel}} 
& Customizable Notifications \& Zones & Campus-specific alerts, building-level settings, adjustable access \\
\cmidrule(lr){2-3}
& Threat Level Identification & Prioritizing incidents, armed assailant alerts \\
\cmidrule(lr){2-3}
& Training, Usability \& Control & Need for training/tutorials, modification restrictions, dispatch vs. direct app use \\
\bottomrule
\end{tabular}
\end{table}

%% file: Tables/Variables.tex
\begin{table*}[t]
\centering
\caption{Descriptions of the variables and  themes included in the ATG Quadrant Map.}
\label{tab:ATG_variables}
\footnotesize
\renewcommand{\arraystretch}{1.12}

\makebox[\textwidth][c]{%
\begin{tabularx}{1.10\textwidth}{p{5.5cm}X}
\hline
\textbf{Figure Label} & \textbf{Description} \\
\hline

\multicolumn{2}{l}{\textit{Survey Variables}}\\
\hline

Law Enforcement Presence & Perceived role of law enforcement in maintaining public safety.\\
Importance of Using AI & Perceived importance of AI for public safety applications.\\
Threats & Perceived safety and security threats in public spaces.\\
System Understanding & Understanding of how the AI system operates.\\
Data Usage Transparency & Transparency regarding how the system uses collected data.\\
Privacy Threat & Concerns about potential privacy risks posed by the system.\\
Tech Beneficial & Perceived benefits of the proposed AI technology.\\
Facial Recognition Use & Opinions regarding the use of facial recognition technology.\\
Notification & Importance of receiving AI-generated notifications and alerts.\\
Area of Concern & Public spaces or crime types considered most concerning.\\

\hline
\multicolumn{2}{l}{\textit{Qualitative Themes}}\\
\hline

Perceived Usefulness & Overall value and usefulness of the AI-enabled system.\\
System Limitations & Perceived limitations of the current system.\\
Operational Challenges/Constraints & Practical challenges affecting deployment or operation.\\
Ethical Views / Concerns & Ethical issues related to AI deployment and use.\\
Advanced Technology Needs & Desired advanced AI capabilities and functionalities.\\
Operational Use Cases & Situations in which the system could be applied.\\
Limitations and Feature Needs & Existing limitations and desired future features.\\
Perceived Benefits & Positive impacts expected from the system.\\
Future Feature Requests & Suggested enhancements for future versions.\\
Contextual Adaptability & Ability to adapt to different operational contexts.\\
Implementation Challenges & Organizational or technical barriers to implementation.\\
System Learning & Ability of the system to improve through learning and feedback.\\
Legal Concerns & Legal and regulatory issues associated with deployment.\\
Real-Time Anomaly Detection & Detection of abnormal events as they occur.\\
Operational Flexibility \& Oversight & Need for flexible operation with human oversight.\\
Scalability \& Context Sensitivity & Ability to scale while adapting to different contexts.\\
Business Insights \& Optimization & AI-generated insights for operational improvement.\\
Operational Efficiency \& Accessibility & Improving efficiency and accessibility through AI.\\
Anomaly Detection for Retail & Application of anomaly detection in retail environments.\\
Customizable Notifications \& Zones & Configurable alerts and monitoring zones.\\
Threat Level Identification & Ability to identify different levels of threat severity.\\
Training, Usability \& Control & User training, usability, and human control considerations.\\

\hline
\end{tabularx}%
}
\end{table*}